\documentclass[twoside,onecolumn]{article}
\usepackage[a4paper]{geometry}
\usepackage[utf8]{inputenc}
\usepackage[OT1]{fontenc}
\usepackage{RR}
\usepackage{hyperref}
\hypersetup{hidelinks}
\usepackage[norule]{footmisc}
\usepackage{amsmath,amssymb}
\usepackage{xcolor}
\usepackage{comment}
\usepackage[title,titletoc,page]{appendix}

\newif\ifshownotes
\shownotestrue

\ifshownotes
\else

\fi

\RRNo{9633}
\RRdate{November 2026}
\RRdater{November 2026}
\RRauthor{%
Reachna Kim\thanks[cnam]{CNAM, Paris, France}\thanks[inria]{Inria Saclay, Palaiseau, France}%
\and Amira Dhaouadi\thanksref{inria},\\%
C\'edric Adjih\thanksref{inria}%
\and Pengwenlong Gu\thanksref{cnam}%
\and Nadjib Achir\thanksref{inria}%
}
\authorhead{Kim, Dhaouadi, Adjih, Gu \& Achir}
\RRtitle{CLIC : communications itératives en boucle fermée \\ pour l'inférence partitionnée}
\RRetitle{CLIC: Closed-Loop Iterative Communications \\ for Split Inference}
\titlehead{CLIC: Closed-Loop Iterative Communications for Split Inference}
\RRnote{\{reachna.kim, amira.dhaouadi, cedric.adjih, nadjib.achir\}@inria.fr, pengwenlong.gu@cnam.fr}
\RRresume{
Le calcul partitionné (\emph{split computing}) répartit un réseau de neurones entre un équipement en périphérie de réseau et un serveur, ce qui permet une inférence distribuée à partir des activations intermédiaires. Cependant, lorsque la bande passante est limitée, la transmission de la représentation complète des caractéristiques devient un goulot d'étranglement. Pour résoudre ce problème, nous proposons CLIC, un cadre de communication itérative en boucle fermée dans lequel le serveur demande progressivement des parties de la représentation, au lieu de recevoir la représentation complète en une seule transmission. Après chaque tour, le serveur complète la représentation partiellement reçue, la fournit à un modèle de tâche, puis décide s'il demande des informations supplémentaires ou s'il met fin à la transmission. Cette boucle itérative (sélection, complétion et arrêt) est pilotée par le serveur à partir des seules informations qu'il a reçues. CLIC est générique et modulaire~: ses composants sont entraînés par apprentissage supervisé, avec des alternatives sans entraînement, et ne nécessitent pas d'apprentissage par renforcement de bout en bout. Nous illustrons et analysons ses performances sur une tâche de segmentation sémantique, et montrons que CLIC réduit le coût de communication tout en conservant l'essentiel des performances obtenues avec une transmission complète. Nous étudions également la compression des caractéristiques, qui réduit la taille des représentations transmises d'un facteur supplémentaire de 20 à 40. Enfin, nous démontrons CLIC dans un autre scénario, où les caractéristiques visuelles sont fournies en entrée à un grand modèle de langage (LLM).
}
\RRabstract{
Split computing divides a neural network model between an edge device and a server, enabling distributed inference using intermediate activations. However, when bandwidth is limited, transmitting the whole feature representation becomes a bottleneck. To address this issue, we propose CLIC, a closed-loop iterative communication framework in which the server progressively requests parts of the representation instead of receiving the complete representation in a single transmission. After each round, the server completes the partially received representation, feeds it to a task model, and decides whether to request additional information or terminate the transmission. This iterative loop (selection, completion, and stopping) is controlled by the server using only the information it has received. CLIC is generic and modular: its components are trained by supervised learning, with training-free alternatives, and do not require end-to-end reinforcement learning. We illustrate and analyze its performance on semantic segmentation, showing that CLIC reduces communication costs while preserving most of the task performance of complete transmission. We also study feature compression to further reduce the payload of transmitted representations by an additional factor of 20 to 40. Finally, we demonstrate CLIC in another scenario where vision features are fed as input to a large language model (LLM).
}
\RRmotcle{intelligence en périphérie, calcul partitionné, transmission progressive, transmission de caractéristiques}
\RRkeyword{edge intelligence, split computing, progressive transmission, feature transmission}
\RRprojet{TRiBE}
\RCSaclay

\begin{document}
\makeRR

\tableofcontents
\newpage

\newcommand{\figarch}{%
\begin{figure*}[t]
\centering
\includegraphics[width=\textwidth]{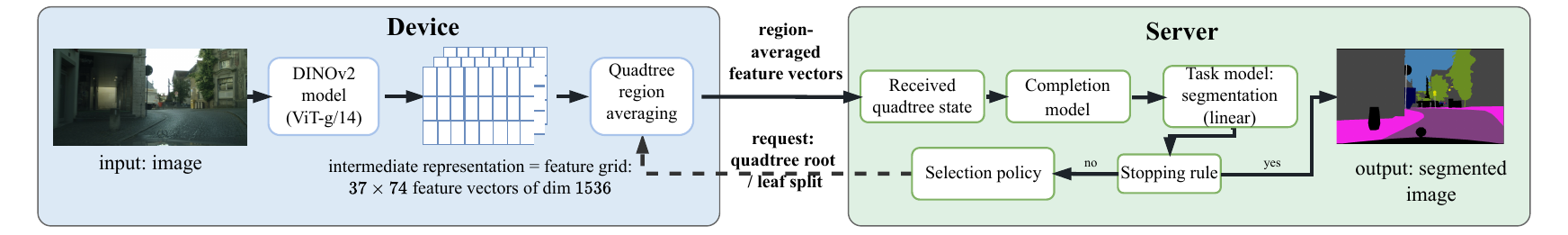}
\setlength{\abovecaptionskip}{-5mm}
\caption{Closed-loop transmission. The device extracts and stores the DINOv2
feature grid. The server receives region information, estimates the missing
features, produces the task output, and either stops or requests another
region.}
\label{fig:arch}
\vspace{-4mm}
\end{figure*}}

\color{black}
\section{Introduction}
Recent advances in vision models have enabled demanding perception tasks in Internet of Things (IoT) applications such as intelligent transportation, mobile robotics, and smart-city monitoring.
For example, an IoT camera fixed on a vehicle or at the roadside may need to identify roads, vehicles, and pedestrians while communicating with a remote server. Running a large vision model entirely on the device can be limited by computation, memory, or energy, while sending all visual data to the server can be a substantial communication cost.
Split computing addresses this trade-off by distributing inference between an IoT device and an edge server~\cite{shi2016edge,matsubara2022split}. The device executes the first part of the model and transmits an intermediate representation, which the server uses to complete the inference task. Without precluding this, we consider a modern form of split computing, where the model on the device is a full-fledged foundation model, and the model on the server is an entire task model (possibly changing over time), up to a large language model. A vision foundation model yields a grid of feature vectors, one per image patch, that can be reused across downstream tasks such as semantic segmentation, depth estimation, or classification. But this feature grid can itself be large, and its transmission over a bandwidth-limited link becomes the communication bottleneck.

Most split-computing work reduces the representation before it is transmitted. BottleNet and BottleNet++~\cite{eshratifar2019bottlenet,shao2020bottlenet} insert a learned bottleneck at the split point to reduce the size of the intermediate representation. Other approaches compress feature representations~\cite{choi2018deep,cohen2020lightweight}, prune less informative features~\cite{jankowski2020joint}, or learn task-oriented representations that preserve useful information for inference rather than reconstruction~\cite{shao2022task}. For transformer-based models, recent work reduces communication by selecting or compressing task-relevant tokens before transmission~\cite{devoto2025adaptive,zhu2026dinolink}. 
In these approaches, the device decides what to send before the server has received anything. 
Progressive transmission instead iteratively sends  the representation over multiple rounds. ProgressFTX~\cite{lan2023progressftx} transmits features for split classification according to an importance order and supports adaptive stopping, while PLIT~\cite{zhang2025plit} progressively transmits the levels of a hierarchical latent representation, refining the reconstruction as more information is received. 
Both ProgressFTX and~\cite{devoto2025adaptive} target only classification tasks, where the final output represents much less information (a single label), compared to our targeted tasks that require dense prediction, e.g., a label for each pixel for segmentation.
Closer to our approach, active acquisition methods select new observations from the current partial state, as in recurrent visual attention~\cite{mnih2014recurrent} and MRI acquisition~\cite{bakker2020experimental}.

Although these approaches reduce communication, two limitations remain. First, most of them focus on a classical form of split computing: an existing model for a specific task is split in two at a chosen internal layer. Second, progressive schemes can adapt how much information is sent, but the order of transmission is typically given by a precomputed importance ranking or representation hierarchy, instead of the content that has been received so far. 
A closed-loop scheme that decides what to send next based on what is currently received faces another challenge:
the server must perform the task from an incomplete representation and estimate the value of each possible request without access to the complete representation or the ground truth. To serve different tasks, the scheme should also be modular, with components that could be trained separately rather than in a coupled way, e.g. by end-to-end reinforcement learning.

In this paper, we propose CLIC, a closed-loop iterative communication protocol for progressive feature transmission in split inference. Specifically, the device initially sends only part of the feature representation; the server then completes the partial representation, performs the downstream task, and decides whether to request additional information or to stop. The representation is organized as a quadtree~\cite{samet1984quadtree}, and a gain estimator predicts the task improvement expected from refining each region. 
We formulate this process as a sequential decision problem under a communication budget. This allows us to derive a rule for selecting requests in each round, based on a gain estimator trained by supervised learning, with support for adaptive stopping.
CLIC is thus modular: components can be pretrained independently, used off the shelf, or trained separately, and also admit training-free alternatives.
\looseness=-1
Experimental results show that CLIC reduces communication while preserving much of the task performance of complete transmission, with further tenfold savings from feature compression, 
and that the progressive transmission protocol also applies to vision-language inference.

The rest of this paper is structured as follows. Section~\ref{sec:model} describes 
the system model and formulates the problem. Section~\ref{sec:proposed} presents the proposed method. Section~\ref{sec:eval} presents the evaluation on semantic segmentation and visual question answering, and Section~\ref{sec:conclusion} concludes the paper.

\section{System Model and Problem Formulation}
\label{sec:model}

In this section, we first describe the closed-loop framework in a general form and then formulate the problem of maximizing task performance under a communication budget.

\subsection{System Model}

We consider the device--server system of Fig.~\ref{fig:arch}. The device applies an encoder $E$ to an input $x$ and keeps the resulting representation $Z=E(x)$ locally; the encoder is fixed, task-independent, and the only model executed on the device. The server runs a task model $f$ that requires $Z$, or an estimate of it, to produce an output $\hat{y}$.
\figarch%
Instead of transmitting the entire $Z$,
the device sends a collection of units $\{z_i\}_{i\in\mathcal{I}}$.
Each unit is a part or a summary of the representation: a spatial region, an image patch, a token, a latent vector, etc.
Their exact form depends on the application. 
Upon a server trigger, transmission begins with an initial unit sent by the device.
Each follow-up round $t$ consists of the following steps:

\subsubsection{Transmission}
After receiving a request from the server, the device transmits the corresponding units. Let $\mathcal{O}_t\subseteq\mathcal{I}$ denote the indices of the units received by the server after round $t$, and let $Z_{\mathcal{O}_t}=\{z_i:i\in\mathcal{O}_t\}$ denote the corresponding received information. Let $c_0$ denote the communication cost of the initial unit. Each subsequent request $a$ has a communication cost $c(a)$ equal to the size, in bytes, of the units returned by the device. Request messages contain only unit indices, and their communication cost is neglected.

\subsubsection{Completion}
The task model $f$ is trained on complete representations, whereas the server has only the partially received information $Z_{\mathcal{O}_t}$.
A completion model $\Phi$, either training-free or trained, estimates the complete representation from the received units,
\begin{equation}
\hat{Z}_t=\Phi\!\left(Z_{\mathcal{O}_t}\right).
\label{eq:completion_model}
\end{equation}

\subsubsection{Task inference}
The server applies the task model to the completed representation,
\begin{equation}
    \hat{y}_t = f(\hat{Z}_t).
    \label{eq:task_output}
\end{equation}

\subsubsection{Decision}
After task inference, the server decides whether to request additional information or to stop. Let $\mathcal{A}_t$ denote the set of feasible requests at round $t$. This set may depend on the information already received, for example when a region can be refined only after it has itself
been received. The server selects an action $a_t\in\mathcal{A}_t\cup\{\mathrm{stop}\}$ using only the information available at the server. If $a_t=\mathrm{stop}$, the current task output $\hat{y}_t$ is taken as the final output. Otherwise, the selected request is sent to the device and the next transmission round begins. If transmission stops after $T$ rounds, the cumulative communication cost is
\begin{equation}
C_T=c_0+\sum_{t=0}^{T-1}c(a_t).
\label{eq:cost}
\end{equation}

The components are trained sequentially rather than end to end: the task model, then the completion model, then the gain estimator; changing one component requires retraining only those trained after it.

\subsection{Problem Formulation}

The objective is to maximize task performance under a communication budget. We consider communication cost in terms of transmitted payload and neglect communication and feedback latency. Let $u(\hat{y},y)$ denote the task utility of output $\hat{y}$ with respect
to the ground-truth target $y$, and let $\mathcal{H}_t$ denote the
information available at the server after round $t$, namely
$Z_{\mathcal{O}_t}$ and the previous requests. A policy $\pi$ maps this
information and the remaining budget $b_t$ to an action,
$a_t=\pi(\mathcal{H}_t,b_t)$, with
$b_0=B-c_0$ and
$b_{t+1}=b_t-c(a_t)$. The policy determines which requests are made and
when transmission terminates; it has access to neither $Z$ nor $y$. After
$T$ rounds, the final output is $\hat{y}_T$ and the communication cost
$C_T$ is given in~\eqref{eq:cost}. The optimal transmission policy is
obtained by solving
\begin{equation}
\tag{P1}
\begin{aligned}
    \max_{\pi}\quad &
    \mathbb{E}_{(x,y)\sim\mathcal{D}}
    \left[ u(\hat{y}_T,y) \right]
    \\
    \text{s.t.}\quad &
    C_T \leq B .
\end{aligned}
\label{prob:P1}
\end{equation}

Problem~\eqref{prob:P1} is a sequential decision problem because each
request changes the information available at the server and the requests
that can be made later. Let $V_t(\mathcal{H}_t,b_t)$ denote the maximum
expected task utility achievable from $\mathcal{H}_t$ with remaining budget
$b_t$, so that $V_0(\mathcal{H}_0,B-c_0)$ is the optimal value of
Problem~\eqref{prob:P1}. The Bellman recursion is
\begin{equation}
V_t(\mathcal{H}_t,b_t) = \max\Bigl\{\mathbb{E}\bigl[u(\hat{y}_t,y)\bigm|\mathcal{H}_t\bigr],\;
\max_{\substack{a\in\mathcal{A}_t\\ c(a)\leq b_t}}
\mathbb{E}\bigl[V_{t+1}(\mathcal{H}_{t+1},b_t-c(a))\bigm|\mathcal{H}_t,a\bigr]\Bigr\},
\label{eq:bellman_budget}
\end{equation}
where the first term corresponds to stopping at round $t$ with the current
output $\hat{y}_t$, and the second to
sending
a feasible request $a$,
with cost
$c(a)$, and continuing from the updated information
$\mathcal{H}_{t+1}$.

Dynamic programming
for solving~\eqref{eq:bellman_budget} exactly would require
enumerating all possible server states (an exponential number of combinations).
Reinforcement learning or search-based methods could approximate the
solution, but evaluating long-term decisions would require repeated
completion and task-model evaluations over many possible future requests.
We instead exploit the fact that the complete representation $Z$ and the
ground-truth target $y$ are available during training. This lets us
evaluate the immediate task effect of each possible request exactly and estimate
it by supervised learning on one-step gains.

\color{black}
\section{Proposed Method: CLIC}
\label{sec:proposed}

In this section, 
we simplify the sequential problem into a rule applied at each round
(Section~\ref{subsec:greedy}) and then describe the three main components: the
quadtree-based transmission (Section~\ref{subsec:quadtree}), the
completion model (Section~\ref{subsec:completion}), and the gain estimator used
to evaluate possible requests (Section~\ref{subsec:estimators}). Implementation
and training details are given in Section~\ref{sec:eval}.

\subsection{Greedy Request Selection}
\label{subsec:greedy}

\subsubsection{One-step approximation}
We replace the value of continuing in \eqref{eq:bellman_budget}, which accounts for all future requests, by the task utility obtained right after the next request, as if transmission stopped then:
\begin{equation}
    V_{t+1}(\mathcal{H}_{t+1},b_{t+1})
    \approx
    \mathbb{E}\left[
        u(\hat{y}_{t+1},y)
        \mid
        \mathcal{H}_{t+1}
    \right].
    \label{eq:onestep}
\end{equation}
Under this approximation, the decision at round $t$ is based on the expected
immediate utility gain of each feasible request,
\begin{equation}
    \Delta U(a\mid\mathcal{H}_t)
    =
    \mathbb{E}\left[
        u(\hat{y}_{t+1},y)
        -
        u(\hat{y}_t,y)
        \mid
        \mathcal{H}_t,a
    \right],
    \label{eq:gain}
\end{equation}
where $\hat{y}_{t+1}$ is the task output after request $a$ has been processed
and the received information has been updated.

\subsubsection{Selection rule}
Since requests may differ in cost, we further normalize their gain by $c(a)$, a common ``cost-benefit'' heuristic.
The request at round $t$ is therefore
\begin{equation}
\tag{P2}
    a_t^{*}
    =
    \arg\max_{\substack{a\in\mathcal{A}_t\\ c(a)\leq b_t}}
    \frac{\Delta U(a\mid\mathcal{H}_t)}{c(a)}.
    \label{prob:P2}
\end{equation}
Problem~\eqref{prob:P2} is a greedy one-step approximation of
Problem~\eqref{prob:P1}: it selects the request with the largest immediate
improvement per unit of cost without considering its effect on later
decisions. The gain in~\eqref{eq:gain} depends on $Z$ and $y$, which are
not available at the server during inference. Therefore, Section~\ref{subsec:estimators}
replaces it with a gain estimate computed from information available at the server.

\subsection{Quadtree-Based Progressive Transmission}
\label{subsec:quadtree}

In this work, the representation $Z$ is the spatial feature grid
produced
by DINOv2~\cite{oquab2024dinov2}, for each input image. 
The device gets
an $H\times W$ grid of $D$-dimensional feature vectors.
The grid is transmitted progressively as a quadtree~\cite{samet1984quadtree}.
Each region $q$ covers a rectangle
$\mathcal{R}_q$ of the grid, and its transmission unit is the average feature
vector over that region,
\begin{equation}
    z_q
    =
    \frac{1}{|\mathcal{R}_q|}
    \sum_{(h,w)\in\mathcal{R}_q}
    Z_{h,w},
    \label{eq:region_average}
\end{equation}
where $Z_{h,w}$ is the feature vector at grid position $(h,w)$.

Transmission starts with the root region, which covers the whole grid: it is
sent without a request.
When the device receives a request, it subdivides the
selected region and returns the average feature vector of each new subregion.
On the server, these vectors replace the average vector of the selected region, which is no longer used.
We refer to this operation as a \emph{refinement}.
The feasible set $\mathcal{A}_t$ is the set of current regions that can still be subdivided at round $t$.
Since neighboring feature vectors of vision foundation models are similar, the average of a region still describes its content well.
A refinement returns four subregion vectors, or two when the region is only one cell wide or high.
Requests may therefore have different
communication costs, which is the reason for the normalization by $c(a)$
in~\eqref{prob:P2}. See Section~\ref{sec:eval} for the grid dimensions, numerical precision, and corresponding communication costs.

\subsection{Feature Completion}
\label{subsec:completion}

After each round, the server holds one average feature vector for each
current region. Because the task model $f$ requires a complete
representation, the completion model $\Phi$ turns these region averages
into an estimate $\hat{Z}_t$ of the full feature grid. We consider one training-free method and two trained models.

\subsubsection{Region filling}
Each grid position takes the average vector of the region that contains it,
producing a piecewise-constant estimate of the representation. This method
requires no training and is labeled \emph{flat} in Fig.~\ref{fig:results}.

\subsubsection{TokenCompleter}
TokenCompleter is a trained model that predicts a feature vector at every
grid position from the received region averages and a map of their sizes.
For training, we simulate partial transmissions from full feature grids,
yielding partially received grids.
The loss combines the reconstruction error on the DINOv2 features and the loss
of the fixed task model $f$ on the completed representation.

\subsubsection{ViT-MAE}
As a point of comparison, we adapt ViT-MAE~\cite{he2022mae} to partial
DINOv2 representations by retaining its pretrained encoder blocks and adding
input and output projection layers. It receives the same inputs as
TokenCompleter and is trained on the same data with the same loss.

\subsection{Gain Estimation}
\label{subsec:estimators}

Problem~\eqref{prob:P2} requires the gain of each possible request. We
measure this gain by the reduction in the task loss $\mathcal{L}$ of $f$ on
the current input. Let $Z_{\mathcal{O}_t}^{\,a}$ denote the received
information after request $a$. The one-step gain is
\begin{equation}
    g_t(a)
    =
    \mathcal{L}\!\left(
        f(\Phi(Z_{\mathcal{O}_t})),y
    \right)
    -
    \mathcal{L}\!\left(
        f(\Phi(Z_{\mathcal{O}_t}^{\,a})),y
    \right),
    \label{eq:gain_target}
\end{equation}
where a positive value indicates that the request reduces the task loss.
This corresponds to $\Delta U(a\mid\mathcal{H}_t)$ in~\eqref{eq:gain} when
$u=-\mathcal{L}$. During training, the complete representation $Z$ and the
ground-truth target $y$ are available. We can therefore
compute this gain exactly for every feasible request in each partial state,
and learn to predict it.

\subsubsection{Variogram}
The Variogram estimator ignores the feature content and estimates the gain of
a possible request from the depth and relative area of the corresponding
region, using statistics computed from the training data.

\subsubsection{GainEstimator}
GainEstimator is a trained model that predicts the gain $g_t(a)$ of a
request. Its input $\xi_t(a)$ is the received average vector of the region to
refine, plus ten scalars: the position, size, area, and quadtree depth of the
region, the number of subregions it would return, and the current round. The
prediction is
\begin{equation}
    \widehat{g}_t(a)
    =
    G_{\theta}\!\left(\xi_t(a)\right),
    \label{eq:gain_predictor}
\end{equation}
where $\theta$ denotes the estimator parameters. It is trained with the
gains~\eqref{eq:gain_target} as targets.

At inference, the server solves~\eqref{prob:P2} with $\widehat{g}_t(a)$ in
place of $g_t(a)$. It also uses $\widehat{g}_t(a)$ for adaptive stopping: it
stops when the largest predicted gain per unit cost falls below a threshold
$\tau$.
With $\tau$ tuned on a separate split, this rule performs like a fixed budget at equal mean payload (Section~\ref{subsec:adaptive-stopping}), as the gain estimator is trained for request selection rather than for stopping; dedicated stopping criteria are left for future work.

\subsubsection{One-step Oracle}
The One-step Oracle computes the true gain~\eqref{eq:gain_target} of every feasible request from $Z$ and $y$ and selects the request with the largest gain, without normalizing by the request cost. Since $Z$ and $y$ are unavailable during inference, it serves only as a reference. Being greedy, it is not an optimal solution of~\eqref{prob:P1}.

\section{Evaluation Results}
\label{sec:eval}

We first evaluate how request selection, feature completion, and feature compression affect semantic segmentation under a communication budget, and then apply CLIC to visual question answering with a different task model.

\subsection{Experimental Setup}

We evaluate the framework on the Cityscapes
dataset~\cite{cordts2016cityscapes} for 19-class semantic segmentation,
where every pixel is labeled with a specific class (e.g., road, car, or
pedestrian). Each image is resized to
$518\times1036$ pixels,
dimensions
which are multiples of the $14\times14$ patch size
used by DINOv2 ViT-g/14.
The encoder therefore produces a $37\times74$ grid
of $1536$-dimensional feature vectors, corresponding to $2{,}738$ vectors
per image. We use the largest DINOv2 model to measure partial-transmission losses against a strong reference,
but naturally smaller versions such as DINOv2 ViT-S/14 could be selected on constrained devices.
All models are trained on the training split, and all results are reported
on the $500$ images of the official validation split.
With FP32 transmission, one feature vector requires $6$~KiB. A quadtree
refinement therefore costs $24$~KiB when four subregion vectors are returned
and $12$~KiB when only two are returned. Transmitting the complete feature
grid requires $16$~MiB.

The task model $f$ consists of a batch-normalization layer followed by a
$1\times1$ convolution applied to the last-layer DINOv2 patch features. It
is trained on complete feature grids and then kept fixed throughout the
progressive-transmission experiments. Segmentation performance is evaluated
using mean per-frame mIoU, i.e., the mIoU of each image averaged over images, and the task loss
$\mathcal{L}$ in~\eqref{eq:gain_target} is the per-pixel cross-entropy loss.

\textit{1) Training details:}
TokenCompleter uses a six-layer transformer encoder with a hidden dimension
of $384$ and eight attention heads. The ViT-MAE baseline reuses pretrained
ViT-MAE-Base transformer blocks, with new projection layers that map between
the DINOv2 feature vectors and the ViT-MAE hidden representation.

GainEstimator is a multilayer perceptron with hidden
dimensions $512$ and $256$. The gain of a request depends on the completion
model. The estimator used with region filling is therefore trained on gains
measured with region filling, and the one trained with TokenCompleter is also
used for ViT-MAE, so that these two configurations differ only in the
completion model.

\textit{2) Protocol and budgets:}
For each image, transmission starts with the root vector and continues for up to $50$ refinements. A maximum vector budget $b$ is evaluated at the last state whose total number of transmitted vectors does not exceed $b$. We evaluate communication budgets from $1$ to $201$ transmitted vectors; the largest budget corresponds to about $7\%$ of the complete feature grid.

In addition to the selection methods of Section~\ref{subsec:estimators}, Uniform always refines the largest current region, which gives a fixed coarse-to-fine order that uses neither feature content nor task information. Uniform corresponds to progressive transmission in a fixed order, as in~\cite{lan2023progressftx,zhang2025plit}, applied to the same quadtree units. 
We do not compare here with~\cite{devoto2025adaptive}, which focuses on
joint source-channel coding~(semantic communications), nor with the concurrent DinoLink preprint~\cite{zhu2026dinolink}, which is complementary: its codec could encode CLIC's units. Appendix~\ref{app:codecs} shows that CLIC outperforms JPEG and JPEG 2000 at low payloads.

\subsection{Task Performance under a Communication Budget}

\begin{figure}[t]
\centering
\includegraphics[width=0.95\columnwidth]
{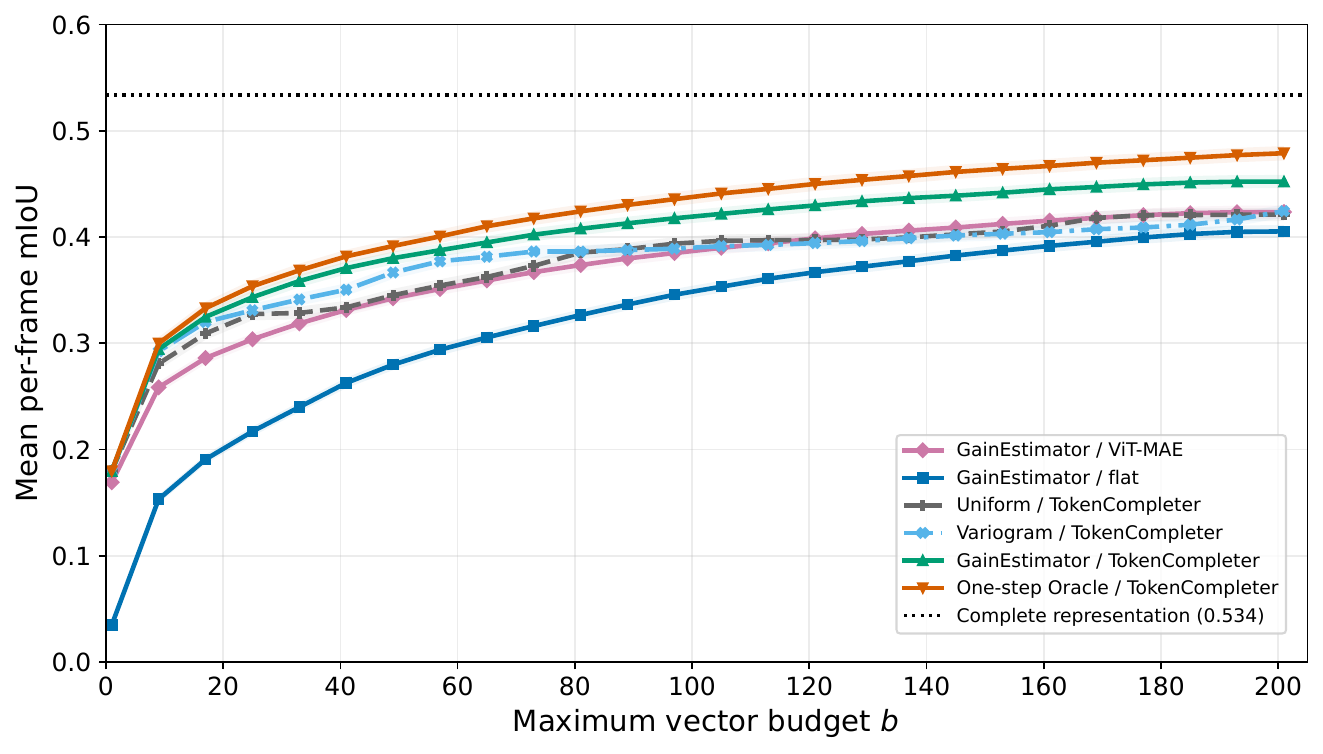}
\caption{Mean per-frame mIoU versus maximum vector budget $b$. Curves are labeled request selection / completion. Uniform, Variogram, GainEstimator, and One-step Oracle use the same TokenCompleter model, allowing a direct comparison of request-selection methods. The dotted line shows performance with the complete representation.}
\label{fig:results}
\end{figure}

Fig.~\ref{fig:results} shows the trade-off between communication and segmentation performance.

To isolate the effect of request selection, Uniform, Variogram, GainEstimator, and the One-step Oracle use the same TokenCompleter model. By using the received feature content, GainEstimator improves over both the fixed order of Uniform and the geometry-based order of Variogram. At the largest budget, $b=201$, GainEstimator achieves a mean per-frame mIoU of $0.452$, compared with $0.421$ for Uniform and $0.424$ for Variogram, corresponding to absolute mIoU gains of $0.031$ and $0.028$, respectively.

The One-step Oracle reaches $0.479$ at the same budget. Since it is a greedy reference rather than an optimum of~\eqref{prob:P1}, this value is not an upper bound, but the gap indicates that better gain estimation could further improve request selection. At this budget, GainEstimator transmits approximately $187$ feature vectors on average, whereas the complete representation contains $2{,}738$ vectors.

Feature completion has an effect of similar size. With the same GainEstimator, TokenCompleter outperforms ViT-MAE at all evaluated budgets, reaching $0.452$ compared with $0.423$ at $b=201$. Region filling, with its own estimator, reaches only $0.405$.

\subsection{Adaptive Stopping}
\label{subsec:adaptive-stopping}

The previous experiment applies a common communication budget to every input.
In a closed-loop system, however, transmission can also terminate when further
refinement is no longer expected to justify its communication cost. We use the
same GainEstimator employed for request selection as a stopping signal. At
each round, the server computes the maximum predicted gain per communication
cost over all feasible requests and stops when this value falls below a
threshold $\tau$.

\begin{figure}[t]
\centering
\includegraphics[width=\linewidth]{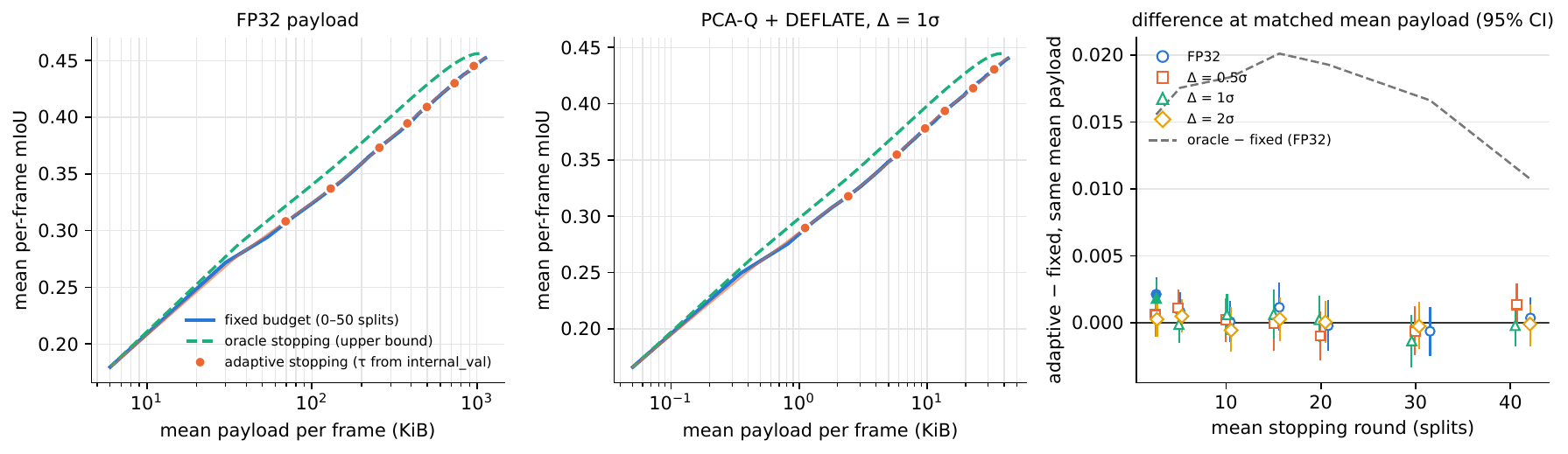}
\caption{Adaptive stopping for GainEstimator with TokenCompleter on the official
validation split, with $\tau$ tuned on a separate split. Left and middle: mean
per-frame mIoU versus mean payload per frame for a fixed budget (0 to 50
refinements), adaptive stopping, and oracle stopping with hindsight (upper
bound), for FP32 and for PCA-Q + DEFLATE with $\Delta=1\sigma$. Right:
difference between adaptive stopping and the fixed budget at matched mean
payload, with 95\% confidence intervals, for the four byte models; the dashed
line shows the advantage of oracle stopping (FP32).}
\label{fig:stopping}
\end{figure}

Fig.~\ref{fig:stopping} compares adaptive stopping with the fixed-budget
evaluation for GainEstimator with TokenCompleter. Varying $\tau$, tuned on a
separate split, changes the amount of information transmitted before
termination. The adaptive curve closely follows the fixed-budget trade-off: at
equal mean payload, the difference is at most $0.002$~mIoU over all operating
points (four byte models, seven budgets each). Adaptive stopping therefore
performs like a fixed budget, as the gain estimator is trained for request
selection rather than for stopping.

Unlike a fixed per-input budget, adaptive stopping allows different inputs to
use different amounts of communication. However, this variation does not yet
translate into a gain. An oracle that stops each input with hindsight improves
the mIoU by $0.011$ to $0.020$ at the same mean payload, which shows that
dedicated stopping criteria could exploit it.

\subsection{Feature Compression}

In this section, we consider a complementary approach to the progressive transmission of features: compressing the features themselves. Feature compression has been widely studied in the literature~\cite{choi2018deep,cohen2020lightweight}, and we experimented with several methods, for instance LIQOS-ViT~\cite{dhaouadi2026liqos}.
For our specific scenario, we use a method inspired by KVTC~\cite{staniszewski2026kvtc}, with two modifications:
we use principal component analysis (PCA) only as a rotation, without dimensionality reduction,
and a single uniform quantization step for all components, instead of per-group bit widths optimized by dynamic programming, as detailed below (this step is PCA-Q). With a uniform step, many coefficients are quantized to 0. As in KVTC, we then use DEFLATE~\cite{deutsch1996deflate} for entropy coding.\par

We compare uncompressed FP32 transmission with PCA, uniform quantization, and DEFLATE (PCA-Q + DEFLATE). Each feature vector is first centered and projected onto a full $1{,}536$-dimensional PCA basis. All PCA components are kept, so the transform is used to decorrelate the feature dimensions rather than to reduce their dimensionality. The coefficients are then uniformly quantized with step $\Delta\in\{0.5\sigma,1\sigma,2\sigma\}$, where $\sigma$ is the root-mean-square per-channel standard deviation of the training features, and encoded with DEFLATE. Compression is applied independently to the initial whole-grid region and to the subregions transmitted after each refinement. The decoded features are used by the unchanged GainEstimator, TokenCompleter, and task model. Request selection continues to use the nominal FP32 request cost, while the figure reports the actual encoded payload after compression.

\begin{figure}[t]
\centering
\includegraphics[width=0.95\columnwidth]{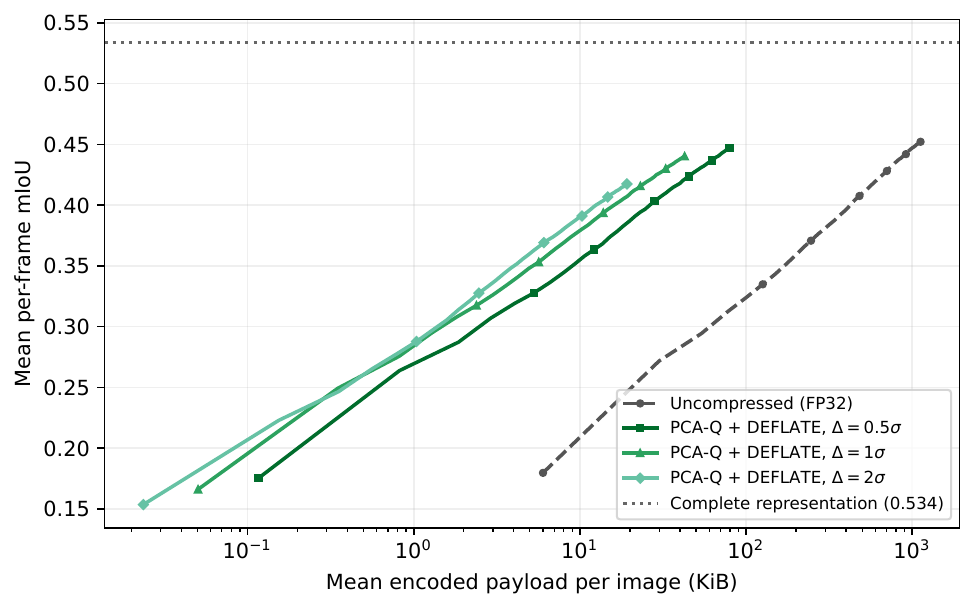}
\caption{Mean per-frame mIoU versus mean encoded payload per image for uncompressed FP32 transmission and PCA-Q + DEFLATE with quantization step $\Delta$. Each curve contains operating points from 0 to 50 refinements. The dotted line shows the performance obtained with the complete representation.}
\label{fig:compression}
\end{figure}

\begin{figure*}[t]
\centering
\begin{minipage}{0.48\textwidth}
    \centering
    \includegraphics[width=0.95\linewidth]{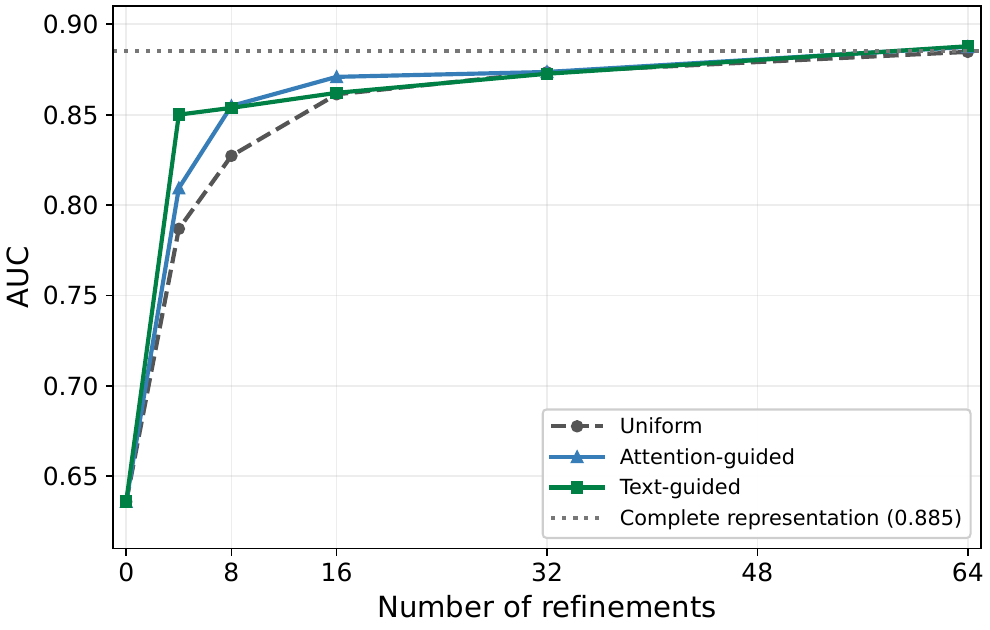}
    \small (a) Object presence
\end{minipage}
\hfill
\begin{minipage}{0.48\textwidth}
    \centering
    \includegraphics[width=0.95\linewidth]{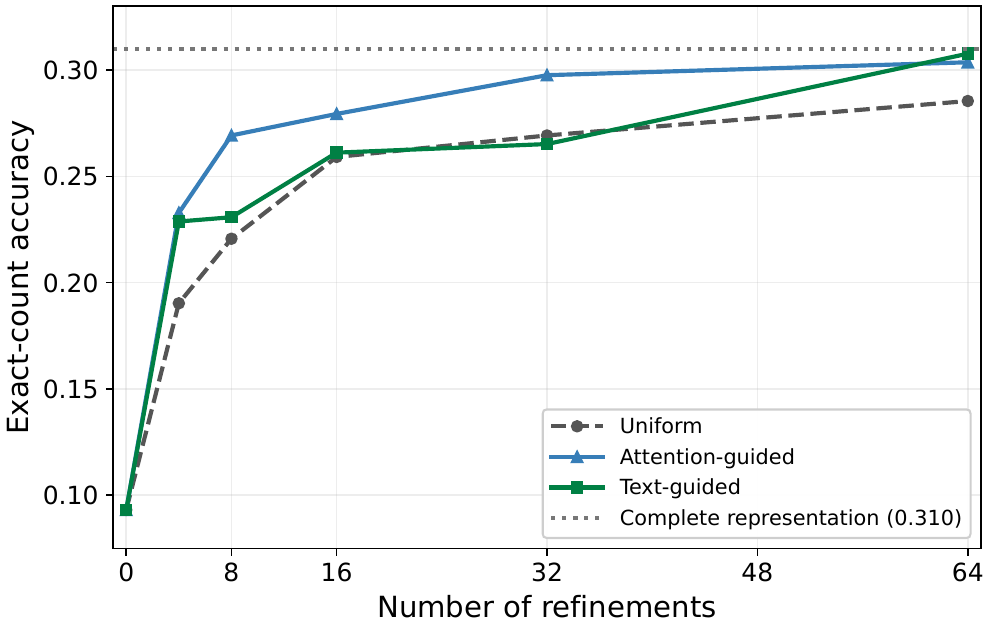}
    \small (b) Object counting
\end{minipage}
\caption{Visual question answering with progressive feature transmission:
(a) AUC and (b) exact-count accuracy versus the number of refinements. Dotted lines indicate performance with the complete representation of each sub-image.}
\label{fig:vqa}
\end{figure*}

As shown in Fig.~\ref{fig:compression}, feature compression reduces the transmitted payload at the cost of some loss in segmentation performance. After $50$ refinements, FP32 transmission achieves $0.452$ mean per-frame mIoU with $1122.6$~KiB per image. With $\Delta=0.5\sigma$, CLIC achieves $0.447$ mIoU with $79.5$~KiB per image, reducing the encoded payload by $93\%$ for an mIoU decrease of $0.005$.
At equal mIoU between $0.30$ and $0.44$, the payload is reduced by a factor of about $20$ to $40$.
At a given payload, a larger $\Delta$ yields a higher mIoU: more coarsely quantized vectors are preferable to fewer precise ones.

\subsection{Extension to Visual Question Answering}

To evaluate CLIC beyond semantic segmentation, we apply the progressive quadtree transmission protocol to visual question answering using a vision-language model.
We select Nemotron-Nano-VL-8B~\cite{nemotron2025}, which is a version of Llama-3.1 with a specific vision foundation model, the C-RADIOv2-H visual encoder, whose features are projected into the input space of the language model (as in any vision-language model).
C-RADIOv2-H is a vision model distilled from several vision models at the same time (e.g., DINOv2, SAM, CLIP)~\cite{ranzinger2024amradio}. We test it on aerial images from the iSAID dataset~\cite{zamir2019isaid}.

We consider $300$ presence questions (e.g., ``Is there a ship in this
image?'') and $494$ counting questions (e.g., ``How many ships are in this
image?''). Since iSAID images are large, each image is cropped into $512\times512$ sub-images, and each sub-image is encoded on the device into a $32\times32$ grid of $1280$-dimensional features. The device progressively sends region averages, while the server uses region filling followed by Nemotron's original visual connector and language model.

We compare uniform, attention-guided, and distilled text-guided selection.
Attention-guided selection refines the region that receives the most attention from the language model at the answer position, divided by the number of vectors it would return; it needs no training. Text-guided selection scores regions by visual-text similarity to the queried object
class and is trained for feature alignment rather than answer accuracy. Neither policy uses the ground truth.
Here, the language model is used unchanged, and both completion and selection based on attention work without training.

Fig.~\ref{fig:vqa}(a) shows that text-guided selection is effective for
presence recognition at low communication budgets. At four refinements, it
achieves an AUC of $0.850$, compared with $0.787$ for uniform and $0.809$
for attention-guided selection. Both differences are statistically
significant (paired bootstrap over questions, $95\%$ confidence). This operating point transmits $17$ vectors ($85$~KiB),
whereas the complete $32\times32$ feature grid requires $5$~MiB and
achieves an AUC of $0.885$.

For counting, the gain is less consistent. Text-guided selection improves
exact-count accuracy over uniform by $3.8$ percentage points at four
refinements, but the difference is no longer significant at eight
refinements, where attention-guided selection performs significantly better.
This difference suggests that the useful request signal depends on the
downstream task: presence can often be answered from evidence in a small
number of relevant regions, whereas counting also requires coverage of
multiple instances and sufficient spatial detail.

\section{Conclusion}
\label{sec:conclusion}

In this paper, we presented CLIC, a closed-loop framework for progressive
feature transmission in split inference. Instead of receiving the complete representation at once, the server progressively requests additional information. On semantic segmentation, CLIC retains $85\%$ of the complete-representation mIoU while transmitting about $7\%$ of the feature vectors, and selection based on the received features outperforms fixed and geometry-based orders. Feature compression further reduces the payload tenfold with limited loss in performance. We also demonstrate that the progressive transmission
protocol can be applied to different downstream inference settings, with the
effectiveness of the request strategy depending on the task. Future work will
investigate task-specific selection and completion strategies and dedicated stopping criteria,
and explore the trade-off
between latency (which is deliberately not considered in this paper) and communication cost,
for example by requesting several regions per round.

\bibliographystyle{IEEEtran}
\bibliography{references}

\clearpage
\begin{appendices}

\section{Comparison with Image Compression}
\label{app:codecs}

Instead of sending the compressed features through CLIC, it is also possible to send the input image compressed with an image compression algorithm, and run the vision model and the task on the server side, with the decompressed image.

For completeness, we provide here a comparison with some standard image compression methods.
The comparison is not the purpose of this work: our goal is to contribute a general, modular transmission protocol and its components to the research on split computing, not to provide a system ready for real-world deployment. The result of any comparison depends on every element of the pipeline (vision model, completion model, request selection, task model, and feature compression), and each of these can be replaced or improved independently, whereas image compression methods benefit from decades of research. The results below should be interpreted as a rough indication for the specific models and scenario we used, not as a general comparison between feature transmission and image compression.

Specifically, we compare with two major methods of image compression that allow progressive
image transmission: progressive JPEG \cite{wallace1992jpeg} and JPEG 2000 \cite{skodras2001jpeg2000}.

\begin{figure}[ht]
\centering
\includegraphics[width=0.8\linewidth]{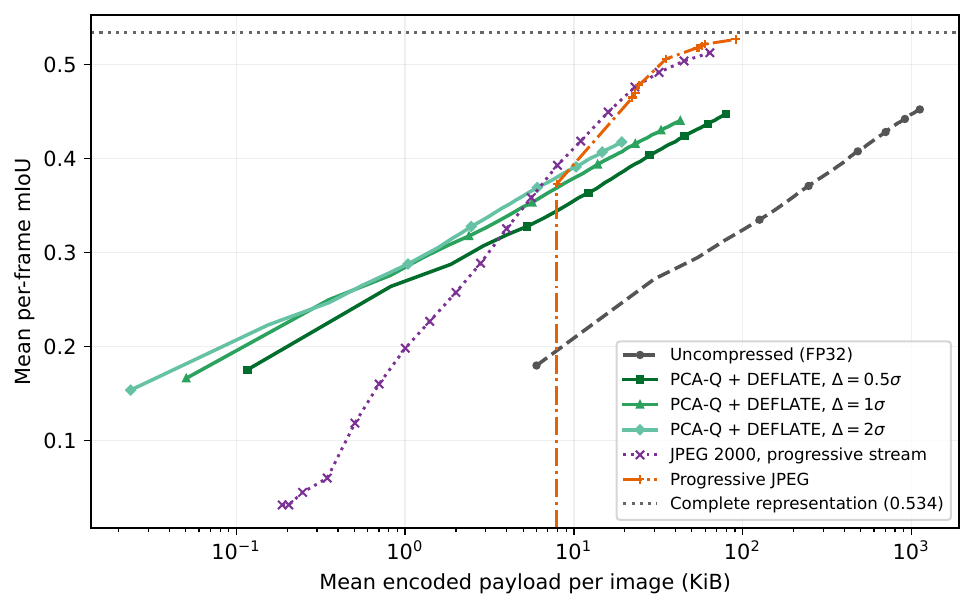}
\caption{{Mean per-frame mIoU versus mean encoded payload per
image for uncompressed FP32 transmission and PCA-Q + DEFLATE with quantization
step $\Delta$ (as in Fig.~\ref{fig:compression}), and for progressive JPEG and
JPEG 2000, whose decoded images are processed by DINOv2 on the server.  Each
CLIC curve contains operating points from 0 to 50 refinements.
The top dotted line
shows the performance obtained with the complete representation.
}}
\label{fig:codecs-seg}
\end{figure}

\begin{figure*}[ht]
\centering
\includegraphics[width=\linewidth]{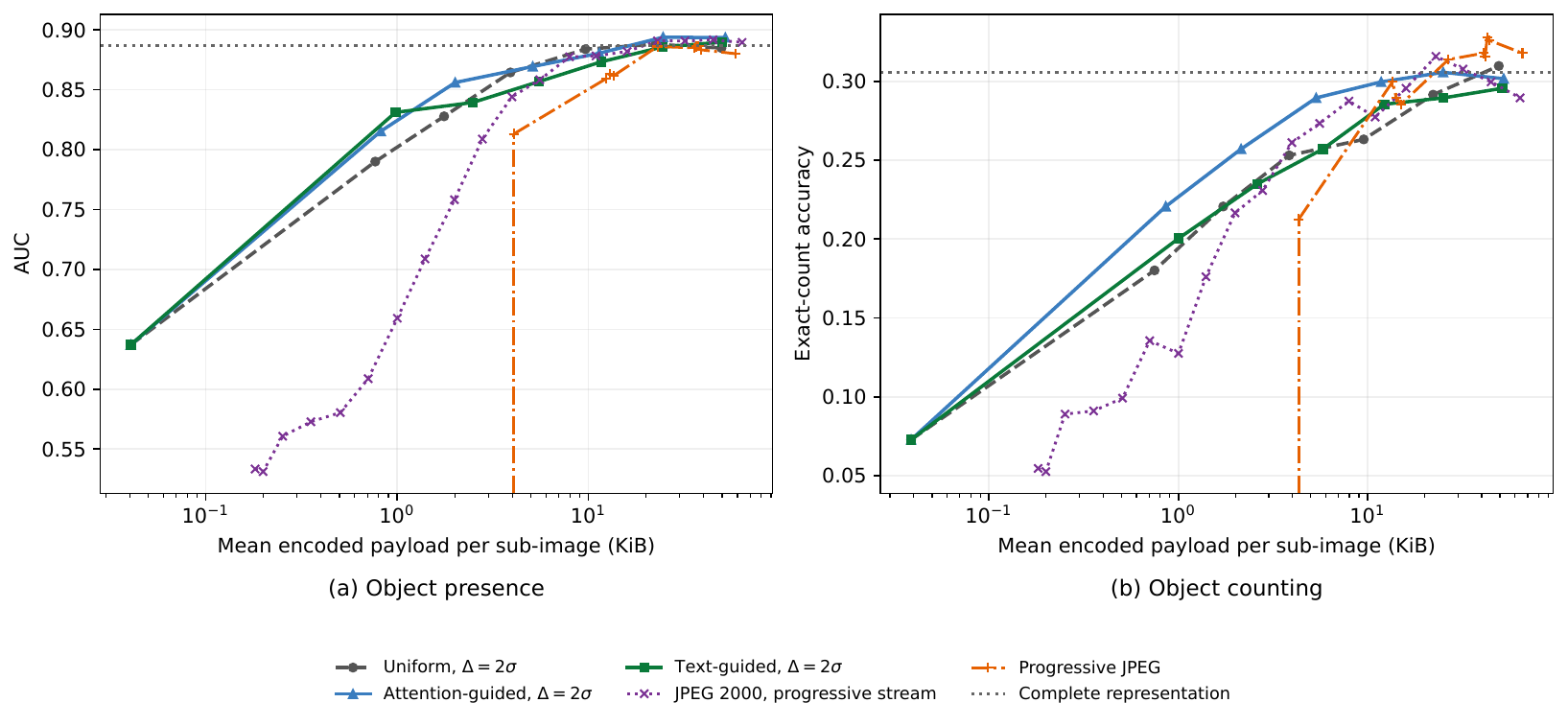}
\caption{{Visual question answering with progressive feature
transmission and image codecs: AUC (presence) and exact-count accuracy (counting)
versus mean payload per sub-image, for CLIC with
text-guided and attention-guided selection and for progressive JPEG and JPEG 2000, whose decoded
sub-images are processed by Nemotron on the server.
Dotted lines indicate performance with the
complete representation of each sub-image.}}
\label{fig:codecs-vqa}
\end{figure*}

We reproduce the results of previous figures by completing them with the results of
progressive JPEG (quality 90/100) and JPEG 2000.
In particular, previous Fig.~\ref{fig:compression} corresponds now,
with the extra curves, to Fig.~\ref{fig:codecs-seg}.
Similarly, previous Fig.~\ref{fig:vqa} corresponds now,
with the extra curves and with the payload instead of the number of refinements on the x-axis, to Fig.~\ref{fig:codecs-vqa}.

As can be seen, progressive JPEG has a cliff, because it cannot compress below $8$~KiB per image in our configuration,
whereas CLIC can send $\approx 100$ vectors with the same payload.
In general, we observe that CLIC is very effective when the total payload is low,
while the codecs can perform better at higher payloads.
Hence, CLIC fits its design scenario well: the very low bandwidth regime, where transmission is assumed to be a scarce resource and should be spared.
The results are even more favorable to CLIC in Fig.~\ref{fig:codecs-vqa}, which shows the same comparison for visual question
answering (Fig.~\ref{fig:vqa}). At low payloads, CLIC outperforms both codecs, and
progressive JPEG has a cliff at about $4$~KiB per sub-image. At larger
payloads, unlike for segmentation, the codecs do not outperform CLIC
(except marginally for counting at the highest payloads): they perform similarly to CLIC, and reach the
performance of the complete representation at a few tens of KiB per sub-image.

\end{appendices}

\end{document}